%% file: main.tex
\documentclass[11pt]{article}
\usepackage[margin=1in]{geometry}
\usepackage{graphicx}
\usepackage{amsmath}
\usepackage{booktabs}
\usepackage[authoryear,round]{natbib}
\usepackage[hidelinks]{hyperref}
\usepackage{setspace}
\title{Persons or institutions? Novelty in the ECB's monetary policy statements}
\author{Martin Feldkircher\thanks{Vienna School of International Studies (DA), Oesterreichische Nationalbank (OeNB)
and Centre for Applied Macroeconomic Analysis (CAMA). E-mail: \texttt{martin.feldkircher@da-vienna.ac.at}. Any views
expressed in this paper represent those of the author only and do not necessarily coincide with those of the
Oesterreichische Nationalbank or the Eurosystem. I would like to thank Paul Hofmarcher, Márton Kardos, Michala Moravcová and Liliia Sablina for helpful discussions and comments, and Jan Kemper for sharing the
hawk-dove scores of Council members' speeches.}}
\date{This version: \today}

\begin{document}
\maketitle

\begin{abstract}
\noindent Central bank statements change little from one meeting to the next, so even small changes in wording can
raise market volatility. We propose a new measure of novelty for the European Central Bank's introductory statement
that compares each section with its own earlier versions, so that the topic is held fixed. Using 235 statements from
2002 to 2025, we find that financial stress leads to more rewriting. How the statement responds to policy uncertainty
and geopolitical risk depends on how far apart the persistent policy preferences (i.e., hawks versus doves) of the
members of the Governing Council are. When preferences are close, the statement is rewritten less as policy
uncertainty rises and more as geopolitical risk rises; when they are dispersed, both responses fade. A statement that
changes little therefore need not mean that nothing has happened. Changes of president and the rotation of voting
rights play only a minor role.
\medskip
\\
\noindent \textit{Keywords}: central bank communication, European Central Bank, institutions, text novelty,
financial stress, uncertainty
\end{abstract}

\newpage
\section{Introduction}\label{sec:intro}

How new is a text? Novelty can be measured lexically, by counting the words that two texts share, or with
contextual text embeddings, which capture meaning beyond the choice of words. Central bank statements are a natural
object for such measures. They are drafted with great care, usually by editing the previous statement, so that
their content changes little from one meeting to the next. For the ECB, \citet{Amaya2015} document that consecutive
introductory statements became more similar until 2013, and \citet{Acosta2015} find the same for the FOMC.

Since statements change so little, small deviations carry weight. \citet{ehrmanntalmi2020} show that more similar
press releases are associated with lower market volatility, while a large change after a run of similar statements
raises it. A central bank can break this pattern on purpose, for example by drafting each statement anew. When the
Bank of Canada moved to drafting ``from a blank page'' in 2013, under Governor Poloz, markets
became less sensitive to the similarity of its statements. The statement also matters beyond financial markets.
\citet{Araujo2025wp} show that embeddings of the ECB's introductory statements help forecast core inflation in the
euro area. Hence, changes in the statement may carry information as well.

In this paper, we make use of the structure of the text to measure how new a statement is. This sets our approach
apart from the literature that relates the tone or sentiment of central bank communication to financial market
outcomes \citep{conradlamla2010, parle2022, gardner2022}. We do not ask in which direction the message points, but
how much of it is new. To measure novelty, we follow \citet{Zimmerman2026}, who embeds every paragraph of 28,606
books and defines the novelty of a paragraph as its cosine distance from the running mean of all preceding
paragraphs. Such a measure captures how much new content a text introduces as it unfolds. However, within a text,
novelty mixes two different things. A paragraph can be new because the text turns to another topic, or because it
says something new about the same topic. For many applications, only the second kind of novelty is of interest.
Central bank statements are a case in point. The ECB's introductory statement moves through the same sequence of
topics at every meeting, from the rate decision to the economic and monetary analysis and the conclusion. Novelty
measured within a statement would mostly pick up this fixed sequence. The similarity measures used so far compare
whole statements and count shared words, so a reshuffling of topics and a change of wording both register as
novelty. We therefore measure novelty across statements and hold the topic fixed. Each section of a statement is
compared with the same section in the preceding statements, so that only the message about a given topic can
change.

With this measure, we ask why the ECB rewrites its statement when it does. Three explanations come to mind. First,
the statement may respond to the environment. Large external shocks, such as the financial crisis, the euro area debt
crisis or the pandemic, change the outlook and the risks that the Governing Council has to communicate. Periods of
high geopolitical risk, policy uncertainty or financial stress may thus call for new wording even when the policy
stance does not change.\footnote{For speeches, \citet{Moschella2020} show that Executive Board members broaden their
topics when public trust falls, and \citet{goutsmedt2024} argue that they reframe the ECB's responsibility for
inflation as the economic environment changes. \citet{Leek2023} finds that the topics of the Executive Board move
together with those of the Bundesbank. Speakers choose the topics of their speeches freely, whereas the President
reads out the introductory statement as a text prepared by the whole Governing Council
\citep{rosaverga2007}. Hence, these findings need not carry over to the statement.} Second, the statement may be the
product of the committee rather than of its members. \citet{Baerg2020} argues that the statement is bargained over in
the committee, with the previous statement as the status quo. A text of this kind changes little from one meeting to
the next, and how much it changes depends on the preferences in the committee. Third, the
statement may follow the persons in charge. Central bankers can act as policy learners, as reputation managers or as
representatives of national interests \citep{Deyris2026}.\footnote{%
\citet{Deyris2026} combine these three views into the image of central bankers as `migrating
birds': governors keep stable hawkish or dovish preferences but switch the arguments they use when inflation
moves from below to above target.} The weight of these motives differs across persons, so a new president or a
different set of voting governors may change what the statement says. This view runs counter to the second one,
in which the committee as a whole writes the statement. In general, which of the three explanations drives the statement is an
open question.

To examine this, we construct the topic-fixed measure of novelty for the five hand-coded sections of 235 introductory statements
from 2002 to 2025 and trace it over time. In a second step, we relate novelty to measures of geopolitical risk, policy uncertainty
and financial stress, controlling for episodes defined by the presidents' terms and the new format of the statement, and ask whether
the policy preferences of the members of the Governing Council shape how the statement responds to external stress.
Finally, we turn to the changes of president and to the rotation of voting rights in the Governing Council. Since 2015, the governors of the five largest
national central banks take turns in going without a vote, following a calendar that is fixed in advance. This
provides variation in who votes that is unrelated to the economic situation. 

Our results can be summarized as follows. First, external stress changes both how much and where the statement is
rewritten. Second, how the statement responds to policy uncertainty and geopolitical risk depends on how far apart
the policy preferences of the members of the Governing Council are. Third, the president and the right to vote play a minor role. Neither changes of president nor the rotation of
voting rights change how much the statement is rewritten. A member whose preferences differ
strongly from those of the others, however, changes how the Council responds to external stress.

\section{Measuring novelty}\label{sec:data}

We focus on the ECB since its statement follows a section structure that is stable enough to be verified by
hand. Our corpus contains the boilerplate-free introductory statements of the ECB's monetary policy press conferences from
2002 to 2025. Each statement is split by hand into five sections, following \citet{feldkircher2026}, namely the rate decision, the economic analysis,
the monetary analysis, structural policies and the conclusion. The rate decision announces the policy decision
together with a general introduction. The economic analysis covers the inflation outlook and the near- to
medium-term risks to price stability, and the monetary analysis covers monetary dynamics and credit conditions. The
conclusion cross-checks the two analyses. The structural section mostly addresses the member states, calling for
sound fiscal policies and structural reforms. From July 2021 onwards, we also subsume the new risk assessment
under the structural section, which is therefore broader from then on. The analytical framework behind these sections is
itself set by the institution. In 2003, for example, the two pillars were renamed and reordered, and the reference
value for money growth disappeared from the introductory statement \citep{holmhadulla2021}. The framework was up for review again in the
2020--21 strategy review \citep{holmhadulla2021}.

We embed each section on its own with a multilingual embedding model (bge-m3) and use a second model (mpnet) as a
cross-model check. Every token vector is normalized to unit length, and a section is represented by the mean of
its token vectors. Novelty of section $s$ at meeting $t$ is the distance between its vector and the mean vector of
the same section in the three preceding statements,
\begin{equation}
  n_{s,t} = \Big\lVert m_{s,t} - \tfrac{1}{3}\textstyle\sum_{k=1}^{3} m_{s,t-k} \Big\rVert .
\end{equation}
Comparing the same section holds the topic fixed, so that the measure is not driven by changes of topic.\footnote{%
As opposed to our measure, \citet{Barron2018} define novelty in the debates of the French Revolution as the change
in the topic mix of a speech relative to the preceding speeches, so that a new topic counts as novel. They also
compare each speech with the following ones, which separates new topics that persist from those that are dropped
soon after.} Within a section,
novelty can still have two sources. A section can report on new developments or indicators, or it can change its
assessment of the same ones. In the ECB's statement, however, each section reports on a largely fixed set of
indicators, for example, money and credit growth in the monetary analysis. Novelty therefore mostly reflects a
change in how these indicators are described and assessed. Comparing with the recent history rather
than the last statement only prevents a short-lived restructuring and its reversal from counting twice. A section
that is repeated verbatim has a distance of exactly zero. However, the sections differ a lot in length
(Figure~\ref{fig:length_words} in the appendix), and the distance falls with length in most sections
(Figure~\ref{fig:length_novelty} in the appendix). We therefore use the residual from a regression on the log length of the current
and the previous section, standardized within section. Negative values indicate that a section is rewritten less
than usual for that section, given its length. After this adjustment, the rank correlation of novelty with
section length is below 0.1 in absolute value in all sections and both embedding models.
As a lexical benchmark, we measure how much the word sequence of a section changes relative to the same section in
each of the three preceding statements and take the mean of the three changes.\footnote{%
We split each section into words, in lower case and without punctuation. The comparison of two sections finds the
blocks of consecutive words that they share, using the Ratcliff--Obershelp algorithm as implemented in Python's
difflib library. Lexical change is one minus the share of the words of both sections that lie in these shared
blocks. It is zero for a section that is repeated verbatim and one if the two sections share no word. Unlike
vectors, texts cannot be averaged, so we take the mean of the three changes rather than the change relative to a
mean.} We adjust this measure for length in the same way as the embedding measure.

\section{Results}\label{sec:results}

\subsection{Novelty over time}\label{sec:time}

\begin{figure}[htbp]
\centering
\caption{Novelty of the ECB's introductory statement by section, 2002--2025}\label{fig:arc}
\includegraphics[width=0.95\textwidth]{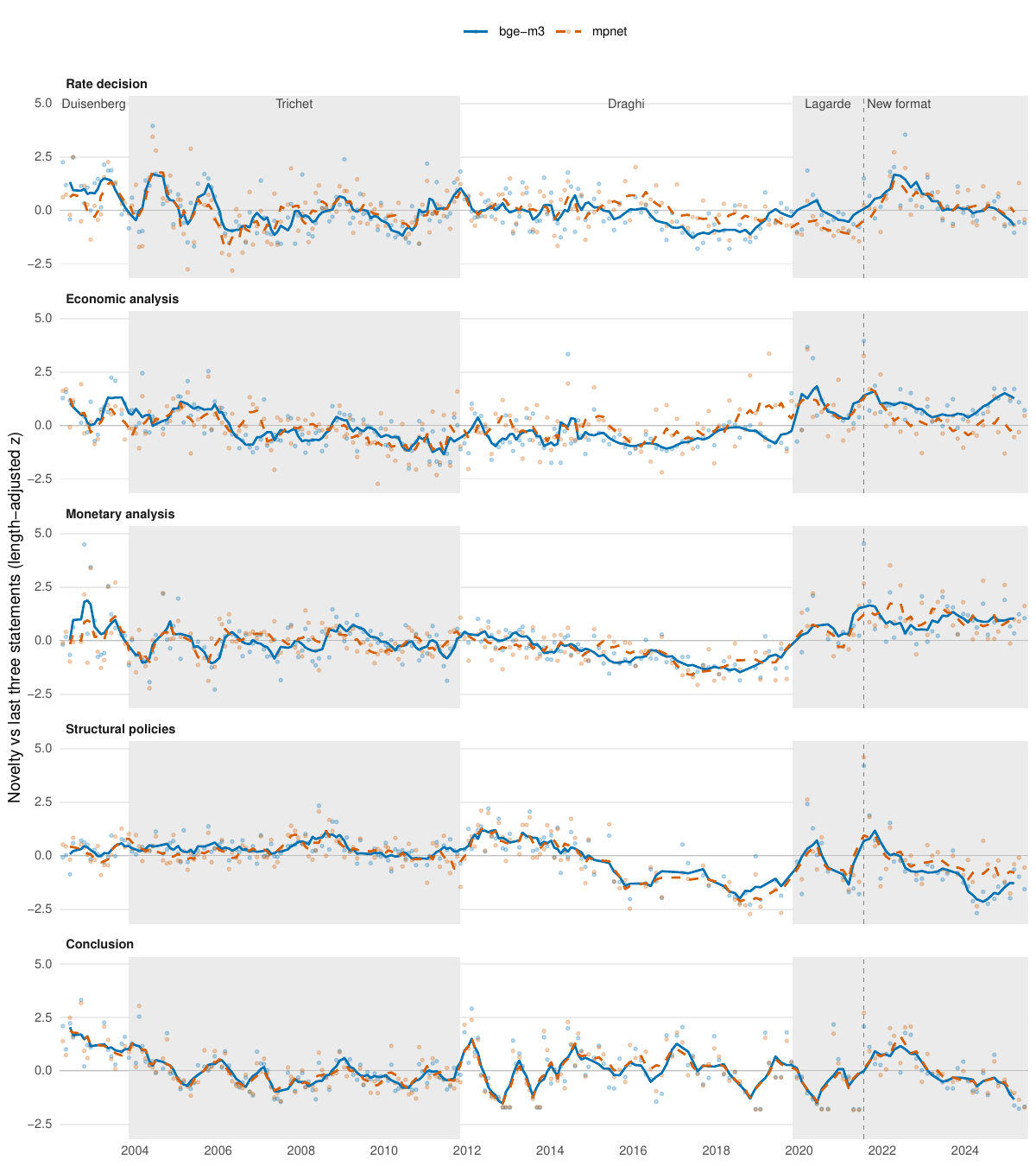}
\begin{minipage}{0.95\textwidth}
\footnotesize \textit{Notes}: Novelty relative to the mean of the last three statements of the same section,
length-adjusted and standardized. Points are meetings, lines centered five-meeting means. Shaded bands and labels
mark the presidents, the vertical dashed line the new format of July 2021.
\end{minipage}
\end{figure}

We first look at novelty over time. Figure~\ref{fig:arc} plots novelty for each section and both embedding models.
The points show the novelty of each statement, the lines a smoothed version, namely the centered mean over five
meetings. The grey shaded areas mark the terms of office of the ECB presidents.

The figure shows that the two embedding models trace almost the same path. Novelty falls in the mid-2000s in most
sections, falls again in the monetary and structural sections in the middle of the Draghi term, and rises in the economic, monetary
and structural sections around 2019/2020. Tests for breaks in the mean with unknown dates confirm these phases
(Table~\ref{tab:breaks} in the appendix). The rise around 2019/2020 coincides with two very different events, namely the change from
Draghi to Lagarde in November 2019 and the outbreak of COVID-19 in March 2020. In the next section, we analyze the
role of external events, such as COVID-19, and of changes of president more systematically. The figure also shows
that novelty differs across sections. When COVID-19 hits in March 2020, the economic, monetary and structural
sections are rewritten heavily. By contrast, the rate-decision section, which announces the policy measures, and
the conclusion are hardly rewritten.

\subsection{External stress}\label{sec:stress}

To see whether these phases follow external stress, we stack the four main sections -- excluding the rate decision
-- of all statements and estimate
\begin{equation}
  n_{s,t} = \alpha_s + \gamma_1 \mathit{GPR}_t + \gamma_2 \mathit{EPU}_t + \gamma_3 \mathit{CISS}_t
  + \sum_{p} \beta_{p} P_{p,t} + \varepsilon_{s,t} ,
\end{equation}
where $\alpha_s$ is a section fixed effect. Three variables measure external stress. $\mathit{GPR}_t$ is the
geopolitical risk index for the euro area of \citet{Bondarenko2026}, which is built from the leading newspapers of the
four largest member states and is available at daily frequency. $\mathit{EPU}_t$ is the news-based economic policy
uncertainty index of \citet{Baker2016}, which is available at monthly frequency and which we average over Germany,
France, Italy and Spain. $\mathit{CISS}_t$ is the daily composite indicator of systemic stress for the euro area of
\citet{Chavleishvili2023wp}, which aggregates stress in the money, bond, equity and foreign exchange markets. For each
meeting, we average the daily indices over the days between the previous and the current press conference, and the
monthly index over the calendar months that this period covers. We take logs of the two news-based indices and scale all three measures to
a standard deviation of one. Geopolitical risk is highest at the start of the Iraq war in 2003 and of Russia's
invasion of Ukraine in 2022. The dummies $P_{p,t}$ control for episodes and equal one if meeting $t$ falls into period $p$, with the Trichet
years as the reference. The periods are the terms of Duisenberg, Draghi and
Lagarde, where we split Lagarde's term in July 2021, when the ECB adopted a new format for the statement after its
strategy review.

The coefficients are common to the four sections, so they measure the change of the statement as a whole
(model~1 in the tables). However, the sections need not move alike. We therefore also estimate the model with
\textit{section-specific} coefficients and test whether these are equal (model~2). The rate-decision section mainly
announces the decision itself, and we estimate the model for it separately (model~3). The standard errors allow for
correlation across the sections of a statement and over time. Table~\ref{tab:main_bgem3_15} reports the results for
the bge-m3 model. The results for the mpnet model and the lexical benchmark are shown in
Tables~\ref{tab:main_mpnet_15} and \ref{tab:main_lex_15} in the appendix.

\input{Tabs/main_bgem3_15}

We start with the \textit{common coefficient} model (model~1) and discuss the episode dummies, which serve as controls. They mark episodes rather than persons: each
covers the term of a president together with everything else that happened during it, such as crises, reviews of the
strategy or the new format of the statement. We turn to the persons directly in Section~\ref{sec:persons}. Our results show that relative
to the Trichet years, statements are more novel in the Duisenberg years, which cover the settling-in of the statement
and the 2003 review of the strategy,\footnote{See also the structural break test in Table~\ref{tab:breaks} in the
appendix, which dates a break around 2005.} and in the new format from July 2021.\footnote{Since novelty compares a
statement with the three preceding ones, the first statements in the new format are novel almost by construction.
Without the first three or six meetings in the new format, the statements remain more novel than under Draghi, but
for the statement as a whole they do not differ significantly from Lagarde's statements in the old format
(Table~\ref{tab:robust_bgem3_15}, panels~A to~C).} Turning to external stress, an increase in financial stress triggers more rewriting, an increase in policy
uncertainty less, whereas geopolitical risk shows no effect on the statement as a whole. The two forms of stress thus
pull the statement in opposite directions. Financial stress calls for new measures that need to be explained, whereas
under policy uncertainty any change in wording risks being read as a signal.

Next, we turn to the model with \textit{section-specific} coefficients (model~2). The higher novelty in the Duisenberg years and under Lagarde is concentrated in the analytical parts of the statement, the economic and the monetary analysis. Turning to external stress, our analysis reveals some interesting, section-specific patterns: First and foremost, higher policy uncertainty lowers
novelty in all four sections, which corroborates the result for the pooled model, but the effect is
significant only for the structural policies. This implies that the Council holds on to its wording when the
environment is hard to read. This is in line with evidence
for the Bank of Japan, which uses ambiguous wording more often when uncertainty is high \citep{Kawamura2019}.
Second, and turning to financial stress, we find evidence for a positive effect on novelty in all sections apart from the economic analysis, significantly so
in the monetary analysis and the structural policies. These are precisely the sections where financial stress shows up: the
monetary analysis covers money and credit, which reflect strains in the banking sector, and in the structural
policies the Council addresses governments, calling for fiscal consolidation and structural reforms, most urgently
during the euro crisis.\footnote{From July 2021 onwards, the structural section also contains the new risk
assessment (Section~\ref{sec:data}), and calls on fiscal policy no longer appear in it.} Hence, the section results again corroborate those of the pooled model. Last, the
picture is more mixed for geopolitical risk, which is associated with lower novelty in the monetary analysis but with
higher novelty in the conclusion. Geopolitical events thus change how the Council sums up its assessment rather than
its analysis of money and credit. For completeness, the last column of Table~\ref{tab:main_bgem3_15} shows the
results for the rate-decision section (model~3). Novelty in this section rises with geopolitical risk and financial
stress, as in the conclusion; both sections state the decision and the reasons for it. The results for the mpnet
model and the lexical benchmark (Tables~\ref{tab:main_mpnet_15} and \ref{tab:main_lex_15} in the appendix) are
broadly similar.

Summing up, external stress changes both how much and where the statement is rewritten. When financial stress is
high, the statement is more novel, whereas it is less novel when policy uncertainty is high. Financial stress goes
along with a rewritten monetary analysis and geopolitical risk with a rewritten conclusion.

\subsection{Policy preferences in the Governing Council}\label{sec:bargain}

The statement is a text of the whole Governing Council \citep{rosaverga2007}, and its members differ in their policy
preferences, that is, in how hawkish or dovish they lean. National governors from more indebted member states argue
more dovishly in their speeches \citep{Heinemann2026}, and diverging tones of the ECB and Bundesbank presidents move
financial markets \citep{Tillmann2019}. \citet{Baerg2020} models the statement as bargained over in the committee,
with the previous statement as the status quo. In her model, the statement is edited more when the preferences of the
chair and the pivotal member are further apart. In her sample of 24 FOMC statements, this relation is positive but
imprecisely estimated. We therefore ask whether the policy preferences in the Council shape how the statement
responds to external stress.

We use the scores of \citet{Heinemann2026}, who classify the speeches of Council members with a large language model
on a scale from $-1$ (dovish) to $+1$ (hawkish). The scores thus capture the preferences that members reveal in
public. Since the scores move with the economic situation, we first regress them on person and quarter fixed effects.
The person effect measures how hawkish a member argues compared with the other members at the same time. For each
meeting, we take the members in office, as reconstructed from the ECB's website, and compute the dispersion of their
person effects. Table~\ref{tab:members_20} in the appendix lists the members, their terms and their person effects. This measure changes only when members leave or join the Council. We add the dispersion and its
interactions with the three measures of external stress to the model of Table~\ref{tab:main_bgem3_15}, with all
continuous variables centered at their means. The model is estimated on the 213 meetings for which the scores are
available. Table~\ref{tab:hawkdove_14} reports the results.

\input{Tabs/hawkdove_14}

\begin{figure}[htbp]
\centering
\caption{Effect of external stress on novelty by the dispersion of policy preferences}\label{fig:me}
\includegraphics[width=0.95\textwidth]{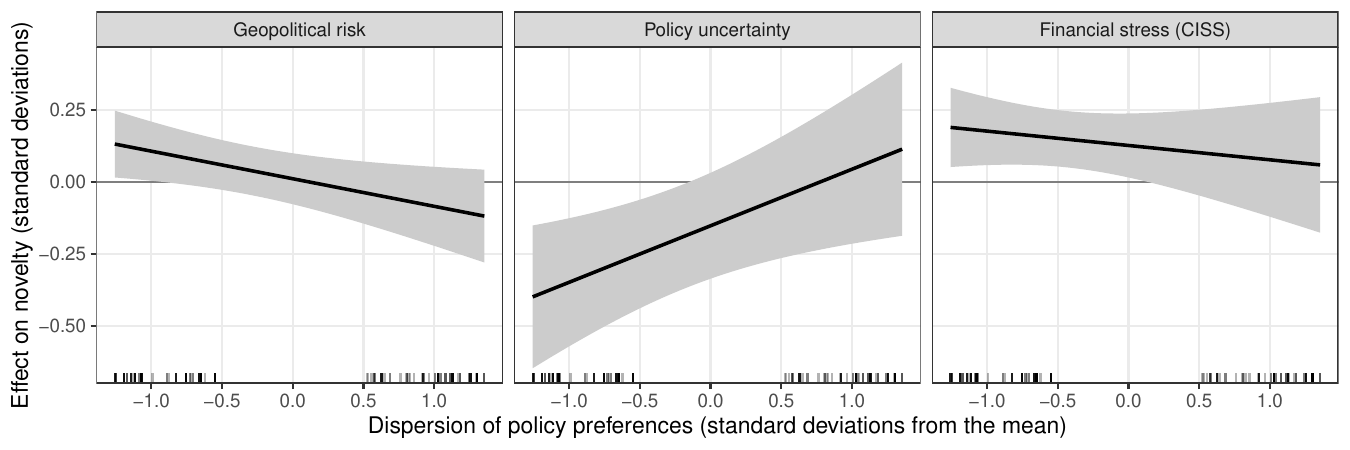}
\begin{minipage}{0.95\textwidth}
\footnotesize \textit{Notes}: Marginal effects of the three measures of external stress on novelty (pooled model of
Table~\ref{tab:hawkdove_14}, bge-m3 model), by the dispersion of the policy preferences of the members in
office. Shaded areas are 90\% confidence bands based on Driscoll-Kraay standard errors. Ticks at the bottom mark the
meetings in the sample.
\end{minipage}
\end{figure}

We start with the statement as a whole (column 1) and focusing on the interaction terms with policy preference dispersion. Here, the interaction of policy uncertainty with
the dispersion of preferences is significantly positive (0.20), the interaction of geopolitical risk is negative ($-0.10$), and
the interaction of financial stress is close to zero. These results also hold for the mpnet model (0.14 and
$-0.12$) and the lexical benchmark (0.27 and $-0.12$).

Since the main effects and the interaction terms have opposite signs, we plot the marginal effects over the range of dispersion observed in the sample. The first panel of Figure~\ref{fig:me} shows the marginal effects of geopolitical risk, varying the degree of policy preference dispersion. The results show that geopolitical risk triggers more rewriting when preferences are close, and its effect turns slightly negative
when they are dispersed. The more dispersed the preferences, the weaker the effect of geopolitical risk. For policy uncertainty, the pattern is reversed. When preferences in the Governing Council are close, higher policy uncertainty leads to less rewriting; only when preferences are dispersed does this effect fade. Last, the effect of financial stress is positive and hardly depends on the dispersion. Looking at the results of the section-specific model, 
the interaction with policy uncertainty is strongest in the conclusion (0.42) and the interaction with geopolitical
risk in the structural policies ($-0.34$) and the rate decision ($-0.22$). 

One reading of these results relates them to how close each kind of stress is to the ECB's mandate. Financial stress
directly affects the money and credit conditions that the Council monitors under its mandate. The statement is
rewritten when financial stress is high, whatever the preferences of its members. Policy uncertainty is close enough
to the mandate that all members hold views about it. When their preferences are close, the Council keeps its
wording, whereas a divided Council rewrites more, in line with the bargaining model of \citet{Baerg2020}.
Geopolitical risk lies furthest from the mandate. When there is no common ground for a new assessment, the previous
statement remains the status quo, and more so the more divided the Council is.

Since the person effects change only when members leave or join the Council, the dispersion of preferences moves in
few steps. The largest steps coincide with the term of Jens Weidmann as president of the Bundesbank from May 2011 to
December 2021, whose person effect (0.91) is far above that of any other member (at most 0.33). The dispersion is
high during his term and low before and after it. The results of this section thus mainly compare the Council with
and without a member whose preferences differ strongly from those of the others.

Summing up, the policy preferences in the Council shape how the statement responds to external stress. A Council with close preferences keeps its wording when policy
uncertainty is high and rewrites more when geopolitical risk is high. In a divided Council, both effects disappear.
Financial stress leads to more rewriting, whatever the preferences in the Council.

\subsection{The president and the right to vote}\label{sec:persons}

Whether the level of novelty differs between presidents over their terms has been answered by the break tests and the regression analysis in Sections~\ref{sec:time} and~\ref{sec:stress}. Both capture the person together
with everything else that happened during a term. In this section, we therefore look at the persons in charge more directly and ask
two questions. First, does a new president, who chairs the Governing Council and presents the statement, rewrite the
statement on taking office? Second, does it matter who holds the vote in the Council?

Since novelty compares a statement with the three preceding ones, a new president who rewrites the statement should
show up as a short burst of novelty after taking office. To judge the size of such a burst, Panel~A of Table~\ref{tab:persons_19} reports novelty at the first statement of
each new president (first statement) and averaged over the three following meetings (meetings 1--3), standardized so that zero corresponds to an
average meeting.

\input{Tabs/persons_19}

The number in brackets shows how unusual this is. For the first statement, it gives the share of all
other meetings with at least as high novelty. For meetings 1--3, we average novelty over every other run of three
consecutive meetings in the sample and report the share of these averages that are at least as high. Our results show that the first
statement of a new president is not rewritten more than usual. In the three meetings after the change to Draghi and
to Lagarde, however, novelty is above average in both embedding models, although about one in ten other runs shows
even higher novelty. These meetings coincide with crises, namely the euro area debt crisis, when the ECB launched its
three-year refinancing operations in the winter of 2011/12, and the outbreak of COVID-19 in March 2020. For the
change to Trichet, novelty is close to that of an ordinary meeting.

Beyond the president, it may matter who holds the vote in the Council. Since January 2015, the governors of the
five largest national central banks share four votes, so that one of them has no vote in each month, following a
calendar that is set in advance. Who lacks a vote at a given meeting therefore does not depend on the economic
situation. Governors without a vote still attend the meeting and take part in the discussion, so the rotation tests
whether the right to vote changes the statement. \citet{Baerg2020} proposes this test for the ECB. We reconstruct the
monthly voting rights from archived versions of the ECB's website and add dummies for the governor without a vote to
the pooled model of Table~\ref{tab:main_bgem3_15} (model~1) and to the model for the rate-decision section (model~3),
estimated on the 84 meetings from January 2015 to June 2025 (Table~\ref{tab:persons_19}, panel~B). For the four
sections, none of the dummies is significant, and they are jointly insignificant. This also holds for the mpnet model
and the lexical benchmark, and when we drop the first meetings in the new format (Table~\ref{tab:rotation_k_17}
in the appendix). With 84 meetings, however, we can only rule out differences larger than
about 0.4 to 0.5 standard deviations of novelty. For the rate-decision section, three dummies are significant on their
own, but the four are jointly insignificant ($p = 0.13$), and none of them is significant for the mpnet model or the
lexical benchmark (Tables~\ref{tab:rotation} and~\ref{tab:rotation_app} in the appendix).

Summing up, the president is not a main driver of novelty. New presidents do not rewrite their first statement more
than usual, and the rewriting in the following meetings coincides with crises. Likewise, the right to vote does not
change the statement, whichever of the large central banks goes without a vote. This is in line with the view that the statement is a committee text that is bargained over in the Council as a
whole.

\section{Conclusion}\label{sec:next}

We measure the novelty of the ECB's introductory statement, holding the topic of each section fixed. External
stress changes both how much and where the statement is rewritten. The statement is rewritten more when financial
stress is high and less when policy uncertainty is high. Financial stress triggers a rewrite of the monetary
analysis and geopolitical risk a rewrite of the conclusion. How the statement responds to policy uncertainty and
geopolitical risk depends on the policy preferences in the Governing Council. When preferences are close, the
Council keeps its wording when policy uncertainty is high, whereas a divided Council does not, in line with
bargaining over the statement with the previous statement as the status quo \citep{Baerg2020}. For geopolitical
risk, which lies furthest from the mandate, a divided Council rather keeps the previous statement. Financial stress,
by contrast, directly changes the money and credit conditions on which the monetary analysis reports, and the
statement is rewritten whatever the preferences in the Council.

The president and the right to vote, by contrast, play a minor role. Changes of president and the rotation of
voting rights have no detectable effect on how much the statement is rewritten: the rewriting after changes of
president coincides with crises, and the right to vote does not change the statement. For the debate on whether individual policymakers shape the ECB's communication, this suggests that the
statement is a text of the committee rather than of the president. A single member whose preferences differ strongly
from those of the others may, however, change how the committee responds to external stress.

These results matter for how the statement is read. Studies that relate the similarity of statements to market
reactions treat an unchanged text as a signal of an unchanged view. Our results suggest that this need not hold. When
policy uncertainty is high, a Council whose members hold similar policy preferences keeps its wording, whereas a
Council with dispersed preferences does not. When geopolitical risk is high, it is rather the Council with dispersed
preferences that keeps the previous statement. Hence, a statement that changes little need not mean that nothing has happened: depending on the shock and on how
far apart the preferences in the Council are, the Council may keep its wording although the environment has changed.

Two extensions go beyond this note. First, novelty has no sign. It tells us how much the message changes, but
not in which direction. A natural extension is to split novelty into a change in the tone of the statement and a
remainder that is new content without a shift in tone. Second, the section-level measure allows a closer look at how the
sections deviate from each other. When the analysis of the economy is rewritten while the sections that convey the policy decision are not,
this gap may indicate pressure on the policy stance. Whether such a gap foreshadows changes in policy is a question
for future work.

\section*{Declaration of generative AI and AI-assisted technologies in the writing process}

During the preparation of this work, the author used Claude Code (Anthropic) as an assistant to improve the
language, expression, and grammar of text written by the author, and to support coding and code streamlining. The
research design, analysis, and manuscript were developed by the author, who iteratively reviewed, revised, and
edited all AI-assisted output and takes full responsibility for the content of the publication.

\bibliographystyle{apalike}
\bibliography{references}

\clearpage
\appendix
\section{Additional results}\label{sec:appendix}

\begin{figure}[htbp]
\centering
\caption{Length of the statement's sections, 2002--2025}\label{fig:length_words}
\includegraphics[width=0.95\textwidth]{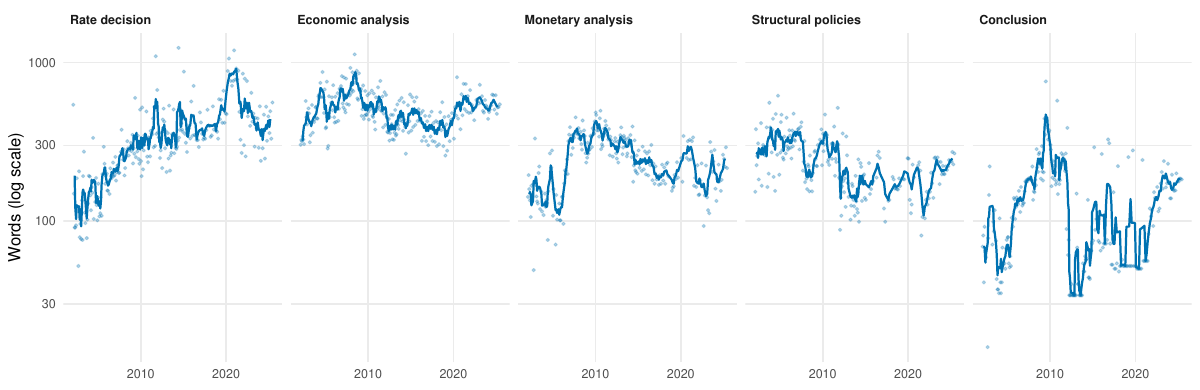}
\begin{minipage}{0.95\textwidth}
\footnotesize \textit{Notes}: Number of words per section. Points are meetings, lines centered five-meeting means.
\end{minipage}
\end{figure}

\begin{figure}[htbp]
\centering
\caption{Novelty before the length adjustment and section length}\label{fig:length_novelty}
\includegraphics[width=0.95\textwidth]{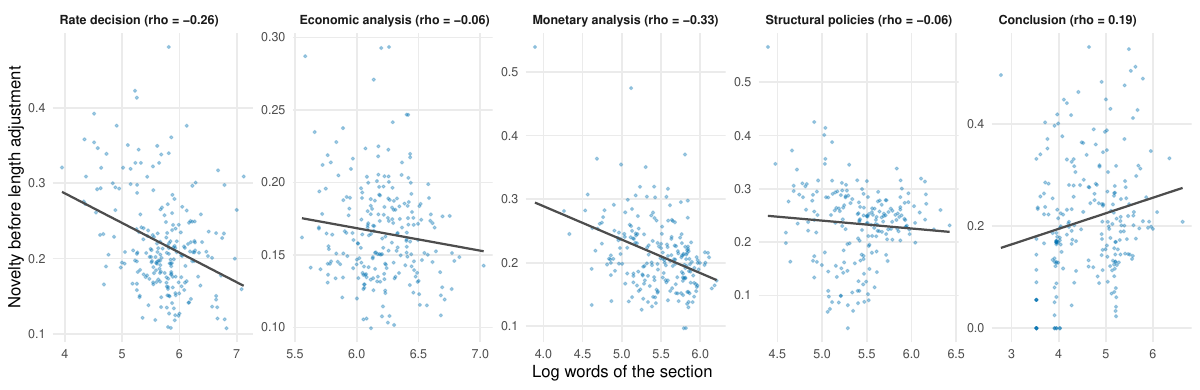}
\begin{minipage}{0.95\textwidth}
\footnotesize \textit{Notes}: Novelty relative to the mean of the last three statements of the same section
(bge-m3) before the length adjustment, against the log number of words of the section.
\end{minipage}
\end{figure}

\input{Tabs/breaks_12}

\input{Tabs/main_mpnet_15}

\input{Tabs/main_lex_15}

\input{Tabs/robust_bgem3_15}

\input{Tabs/rotation_17}

\input{Tabs/rotation_app_17}

\input{Tabs/rotation_k_17}

\input{Tabs/members_20}

\end{document}

%% file: Tabs/main_bgem3_15.tex
\begin{table}[htbp]
\centering
\small
\setlength{\tabcolsep}{3pt}
\caption{External stress and episodes: bge-m3 model}\label{tab:main_bgem3_15}
\begin{tabular}{lccccccc}
\toprule
 & (1) Pooled & \multicolumn{5}{c}{(2) Section-specific coefficients} & (3) Separate \\
\cmidrule(lr){2-2}\cmidrule(lr){3-7}\cmidrule(lr){8-8}
 & Common & Economic & Monetary & Structural & Conclusion & Equal & Rate \\
 &  & analysis & analysis & policies &  & ($p$) & decision \\
\midrule
\multicolumn{8}{l}{\textit{Episodes (reference: Trichet)}} \\
Duisenberg & $1.04^{***}$ & $1.12^{***}$ & $1.24^{***}$ & $0.44$ & $1.49^{***}$ & 0.00 & $0.99^{***}$ \\
 & $(0.18)$ & $(0.33)$ & $(0.37)$ & $(0.27)$ & $(0.33)$ & & $(0.35)$ \\
Draghi & $0.00$ & $-0.19$ & $-0.20$ & $-0.11$ & $0.49^{*}$ & 0.11 & $-0.03$ \\
 & $(0.18)$ & $(0.26)$ & $(0.22)$ & $(0.30)$ & $(0.26)$ & & $(0.32)$ \\
Lagarde, old format & $0.35$ & $1.14^{**}$ & $0.77^{**}$ & $-0.40$ & $-0.07$ & 0.00 & $0.07$ \\
 & $(0.26)$ & $(0.48)$ & $(0.30)$ & $(0.56)$ & $(0.39)$ & & $(0.42)$ \\
Lagarde, new format & $0.84^{**}$ & $1.53^{***}$ & $1.55^{***}$ & $-0.14$ & $0.37$ & 0.00 & $0.29$ \\
 & $(0.38)$ & $(0.41)$ & $(0.42)$ & $(0.62)$ & $(0.48)$ & & $(0.51)$ \\
\multicolumn{8}{l}{\textit{External stress (per standard deviation)}} \\
Geopolitical risk & $-0.05$ & $-0.06$ & $-0.15^{*}$ & $-0.19$ & $0.20^{**}$ & 0.00 & $0.18^{**}$ \\
 & $(0.07)$ & $(0.06)$ & $(0.09)$ & $(0.13)$ & $(0.09)$ & & $(0.09)$ \\
Policy uncertainty & $-0.17^{*}$ & $-0.15$ & $-0.05$ & $-0.26^{*}$ & $-0.19$ & 0.45 & $0.02$ \\
 & $(0.09)$ & $(0.12)$ & $(0.12)$ & $(0.15)$ & $(0.16)$ & & $(0.15)$ \\
Financial stress (CISS) & $0.11^{**}$ & $-0.04$ & $0.18^{**}$ & $0.17^{*}$ & $0.15$ & 0.16 & $0.20^{*}$ \\
 & $(0.05)$ & $(0.09)$ & $(0.07)$ & $(0.10)$ & $(0.10)$ & & $(0.10)$ \\
\midrule
Meetings & 231 & 231 & 221 & 208 & 228 & & 231 \\
Within $R^2$ & 0.09 & \multicolumn{5}{c}{0.27} & 0.17 \\
\bottomrule
\end{tabular}
\begin{minipage}{0.98\textwidth}
\footnotesize \textit{Notes}: Novelty (standardized) on dummies for episodes, defined by the terms of the presidents, with Lagarde's term split at the new format of July 2021, and three measures of external stress. (1) Panel of the four sections with section fixed effects and common coefficients. (2) Same panel, all coefficients section-specific. Equal: $p$-value of the test that a coefficient is equal across the four sections. (3) Rate-decision section alone. Driscoll-Kraay standard errors (four lags). $^{*}$, $^{**}$, $^{***}$: 10\%, 5\%, 1\% level.
\end{minipage}
\end{table}

%% file: Tabs/hawkdove_14.tex
\begin{table}[htbp]
\centering
\small
\setlength{\tabcolsep}{3pt}
\caption{Policy preferences of the Governing Council and external stress: bge-m3 model}\label{tab:hawkdove_14}
\begin{tabular}{lccccccc}
\toprule
 & (1) Pooled & \multicolumn{5}{c}{(2) Section-specific coefficients} & (3) Separate \\
\cmidrule(lr){2-2}\cmidrule(lr){3-7}\cmidrule(lr){8-8}
 & Common & Economic & Monetary & Structural & Conclusion & Equal & Rate \\
 &  & analysis & analysis & policies &  & ($p$) & decision \\
\midrule
Geopolitical risk & $0.01$ & $-0.05$ & $-0.12$ & $-0.16$ & $0.33^{***}$ & 0.00 & $0.18^{**}$ \\
 & $(0.05)$ & $(0.08)$ & $(0.08)$ & $(0.10)$ & $(0.08)$ & & $(0.08)$ \\
Policy uncertainty & $-0.15$ & $-0.17$ & $-0.15$ & $-0.47^{***}$ & $0.10$ & 0.01 & $0.03$ \\
 & $(0.11)$ & $(0.15)$ & $(0.13)$ & $(0.17)$ & $(0.16)$ & & $(0.14)$ \\
Financial stress (CISS) & $0.13^{*}$ & $0.02$ & $0.24^{***}$ & $0.21^{*}$ & $0.08$ & 0.22 & $0.20^{**}$ \\
 & $(0.07)$ & $(0.10)$ & $(0.08)$ & $(0.12)$ & $(0.12)$ & & $(0.10)$ \\
Dispersion & $0.11$ & $-0.27$ & $0.14$ & $0.61^{**}$ & $-0.02$ & 0.00 & $0.07$ \\
 & $(0.18)$ & $(0.21)$ & $(0.25)$ & $(0.26)$ & $(0.18)$ & & $(0.16)$ \\
Geopolitical risk $\times$ disp. & $-0.10^{*}$ & $-0.01$ & $-0.06$ & $-0.34^{***}$ & $-0.02$ & 0.00 & $-0.22^{***}$ \\
 & $(0.05)$ & $(0.07)$ & $(0.07)$ & $(0.10)$ & $(0.08)$ & & $(0.08)$ \\
Policy uncertainty $\times$ disp. & $0.20^{**}$ & $0.13$ & $0.07$ & $0.07$ & $0.42^{***}$ & 0.10 & $0.00$ \\
 & $(0.09)$ & $(0.13)$ & $(0.11)$ & $(0.15)$ & $(0.15)$ & & $(0.12)$ \\
Financial stress $\times$ disp. & $-0.05$ & $0.03$ & $0.03$ & $-0.04$ & $-0.19$ & 0.41 & $0.07$ \\
 & $(0.07)$ & $(0.09)$ & $(0.09)$ & $(0.13)$ & $(0.13)$ & & $(0.09)$ \\
\midrule
Meetings & 213 & 213 & 203 & 190 & 212 & & 213 \\
\bottomrule
\end{tabular}
\begin{minipage}{0.98\textwidth}
\footnotesize \textit{Notes}: Model of Table~\ref{tab:main_bgem3_15} (episode dummies, not shown, and the three measures of external stress) plus the dispersion of policy preferences and its interactions with the three measures of external stress. Policy preferences are the person effects from a regression of the hawk-dove scores of \citet{Heinemann2026} on person and quarter fixed effects; dispersion is their standard deviation across the members in office. All continuous measures are per standard deviation and centered at their means, so that each main term is the effect at the average of the other. Driscoll-Kraay standard errors (four lags). $^{*}$, $^{**}$, $^{***}$: 10\%, 5\%, 1\% level.
\end{minipage}
\end{table}

%% file: Tabs/persons_19.tex
\begin{table}[htbp]
\centering
\small
\caption{The president and the right to vote}\label{tab:persons_19}
\begin{tabular}{lccc}
\toprule
 & bge-m3 & mpnet & Lexical \\
\midrule
\multicolumn{4}{l}{\textit{A. Change of president: novelty [share of other meetings with higher novelty]}} \\
Trichet, first statement & $0.16$ [0.36] & $0.18$ [0.35] & $0.51$ [0.26] \\
Trichet, meetings 1--3 & $0.34$ [0.22] & $0.30$ [0.21] & $0.80$ [0.13] \\
Draghi, first statement & $-0.34$ [0.68] & $-0.48$ [0.79] & $-0.21$ [0.57] \\
Draghi, meetings 1--3 & $0.62$ [0.10] & $0.48$ [0.11] & $0.65$ [0.20] \\
Lagarde, first statement & $-0.43$ [0.77] & $0.02$ [0.45] & $-1.09$ [0.94] \\
Lagarde, meetings 1--3 & $0.73$ [0.08] & $0.59$ [0.09] & $-0.32$ [0.64] \\
\midrule
\multicolumn{4}{l}{\textit{B. Rotation of voting rights, 2015--2025 (reference: Germany without vote)}} \\
France without vote & $0.12$ & $0.18$ & $0.09$ \\
 & $(0.14)$ & $(0.16)$ & $(0.12)$ \\
Italy without vote & $0.11$ & $0.07$ & $0.04$ \\
 & $(0.19)$ & $(0.14)$ & $(0.12)$ \\
Spain without vote & $-0.07$ & $0.01$ & $0.02$ \\
 & $(0.14)$ & $(0.15)$ & $(0.13)$ \\
Netherlands without vote & $0.02$ & $0.08$ & $0.02$ \\
 & $(0.17)$ & $(0.18)$ & $(0.13)$ \\
\midrule
Joint test, $p$-value & 0.827 & 0.680 & 0.955 \\
Minimum detectable effect & 0.41--0.54 & 0.40--0.52 & 0.33--0.37 \\
Meetings & 84 & 84 & 84 \\
\bottomrule
\end{tabular}
\begin{minipage}{0.95\textwidth}
\footnotesize \textit{Notes}: Panel A: novelty of the statement (mean of the four sections) at the first statement of a new president and averaged over the three following meetings, standardized (zero = average meeting). In brackets: share of all other meetings with at least as high novelty; for the three following meetings, share of all other windows of three consecutive meetings that do not overlap with them. Panel B: model~1 of Table~\ref{tab:main_bgem3_15} for the meetings from January 2015 to June 2025, with dummies for the central bank without a vote. Joint test: Wald test of the four dummies. Minimum detectable effect at 80\% power and 5\% level, in standard deviations. Driscoll-Kraay standard errors (four lags) in parentheses. $^{*}$, $^{**}$, $^{***}$: 10\%, 5\%, 1\% level.
\end{minipage}
\end{table}

%% file: Tabs/breaks_12.tex
\begin{table}[htbp]
\centering
\small
\setlength{\tabcolsep}{4pt}
\caption{Breaks in mean novelty with unknown dates}\label{tab:breaks}
\begin{tabular}{llccccc}
\hline\hline
Series & Model & Breaks & Break & 95\% interval & Mean before & Mean after \\
\hline
Rate decision & bge-m3 & 1 & 2005-12 & 2004-11 to 2007-10 & $0.71$ & $-0.15$ \\
 & mpnet & 1 & 2005-05 & 2003-06 to 2010-05 & $0.52$ & $-0.09$ \\[3pt]
Economic analysis & bge-m3 & 2 & 2006-03 & 2005-11 to 2006-08 & $0.70$ & $-0.50$ \\
 &  &  & 2020-01 & 2019-07 to 2020-06 & $-0.50$ & $0.98$ \\
 & mpnet & 2 & 2007-02 & 2005-10 to 2008-03 & $0.35$ & $-0.39$ \\
 &  &  & 2018-03 & 2015-10 to 2019-07 & $-0.39$ & $0.47$ \\[3pt]
Monetary analysis & bge-m3 & 2 & 2015-03 & 2014-11 to 2016-06 & $-0.03$ & $-0.99$ \\
 &  &  & 2020-01 & 2019-06 to 2020-03 & $-0.99$ & $0.94$ \\
 & mpnet & 2 & 2014-06 & 2013-11 to 2015-10 & $-0.04$ & $-0.84$ \\
 &  &  & 2019-09 & 2019-03 to 2020-03 & $-0.84$ & $0.98$ \\[3pt]
Structural policies & bge-m3 & 1 & 2015-06 & 2014-02 to 2015-09 & $0.39$ & $-0.86$ \\
 & mpnet & 2 & 2015-06 & 2014-08 to 2015-09 & $0.32$ & $-1.16$ \\
 &  &  & 2021-06 & 2018-03 to 2023-03 & $-1.16$ & $-0.24$ \\[3pt]
Conclusion & bge-m3 & 1 & 2006-03 & 2004-10 to 2007-06 & $0.67$ & $-0.15$ \\
 & mpnet & 3 & 2006-03 & 2005-07 to 2007-02 & $0.63$ & $-0.36$ \\
 &  &  & 2013-10 & 2012-12 to 2014-09 & $-0.36$ & $0.48$ \\
 &  &  & 2018-01 & 2014-08 to 2019-10 & $0.48$ & $-0.21$ \\[3pt]
Statement (mean of four) & bge-m3 & 3 & 2005-10 & 2005-01 to 2006-07 & $0.47$ & $-0.07$ \\
 &  &  & 2015-03 & 2014-08 to 2016-01 & $-0.07$ & $-0.64$ \\
 &  &  & 2019-07 & 2018-04 to 2019-10 & $-0.64$ & $0.24$ \\
 & mpnet & 3 & 2005-04 & 2004-04 to 2006-08 & $0.36$ & $-0.05$ \\
 &  &  & 2015-06 & 2014-04 to 2016-07 & $-0.05$ & $-0.51$ \\
 &  &  & 2019-09 & 2018-03 to 2020-03 & $-0.51$ & $0.24$ \\
\hline\hline
\end{tabular}
\begin{minipage}{0.95\textwidth}\footnotesize
\textit{Notes:} Bai--Perron tests for breaks in the mean of length-adjusted novelty (vs the mean of the three preceding same-section statements), minimum segment 15\% of meetings, number of breaks chosen by BIC (at most five). Break = last meeting before the break. Intervals assume serially uncorrelated errors and are indicative. Statement = mean over the economic, monetary, structural and conclusion sections.
\end{minipage}
\end{table}

%% file: Tabs/main_mpnet_15.tex
\begin{table}[htbp]
\centering
\small
\setlength{\tabcolsep}{3pt}
\caption{External stress and episodes: mpnet model}\label{tab:main_mpnet_15}
\begin{tabular}{lccccccc}
\toprule
 & (1) Pooled & \multicolumn{5}{c}{(2) Section-specific coefficients} & (3) Separate \\
\cmidrule(lr){2-2}\cmidrule(lr){3-7}\cmidrule(lr){8-8}
 & Common & Economic & Monetary & Structural & Conclusion & Equal & Rate \\
 &  & analysis & analysis & policies &  & ($p$) & decision \\
\midrule
\multicolumn{8}{l}{\textit{Episodes (reference: Trichet)}} \\
Duisenberg & $0.87^{***}$ & $0.91^{***}$ & $0.81^{***}$ & $0.54^{**}$ & $1.37^{***}$ & 0.08 & $0.44$ \\
 & $(0.16)$ & $(0.30)$ & $(0.31)$ & $(0.21)$ & $(0.36)$ & & $(0.40)$ \\
Draghi & $0.14$ & $0.13$ & $-0.13$ & $0.01$ & $0.53^{**}$ & 0.27 & $0.05$ \\
 & $(0.14)$ & $(0.25)$ & $(0.19)$ & $(0.32)$ & $(0.26)$ & & $(0.27)$ \\
Lagarde, old format & $0.43^{*}$ & $0.93^{**}$ & $1.00^{**}$ & $-0.05$ & $-0.10$ & 0.02 & $-0.79^{**}$ \\
 & $(0.23)$ & $(0.43)$ & $(0.41)$ & $(0.49)$ & $(0.35)$ & & $(0.34)$ \\
Lagarde, new format & $0.97^{***}$ & $0.87^{*}$ & $1.84^{***}$ & $0.67$ & $0.48$ & 0.10 & $-0.01$ \\
 & $(0.33)$ & $(0.48)$ & $(0.33)$ & $(0.50)$ & $(0.48)$ & & $(0.42)$ \\
\multicolumn{8}{l}{\textit{External stress (per standard deviation)}} \\
Geopolitical risk & $-0.04$ & $-0.16^{*}$ & $-0.03$ & $-0.17$ & $0.22^{**}$ & 0.00 & $0.17^{*}$ \\
 & $(0.07)$ & $(0.09)$ & $(0.08)$ & $(0.12)$ & $(0.11)$ & & $(0.09)$ \\
Policy uncertainty & $-0.23^{***}$ & $-0.12$ & $-0.21^{*}$ & $-0.39^{***}$ & $-0.20$ & 0.40 & $0.15$ \\
 & $(0.08)$ & $(0.14)$ & $(0.11)$ & $(0.15)$ & $(0.15)$ & & $(0.12)$ \\
Financial stress (CISS) & $0.08$ & $-0.14^{*}$ & $0.20^{**}$ & $0.16^{*}$ & $0.13$ & 0.02 & $0.16^{*}$ \\
 & $(0.05)$ & $(0.08)$ & $(0.08)$ & $(0.09)$ & $(0.09)$ & & $(0.09)$ \\
\midrule
Meetings & 231 & 231 & 221 & 208 & 228 & & 231 \\
Within $R^2$ & 0.07 & \multicolumn{5}{c}{0.20} & 0.15 \\
\bottomrule
\end{tabular}
\begin{minipage}{0.98\textwidth}
\footnotesize \textit{Notes}: Novelty (standardized) on dummies for episodes, defined by the terms of the presidents, with Lagarde's term split at the new format of July 2021, and three measures of external stress. (1) Panel of the four sections with section fixed effects and common coefficients. (2) Same panel, all coefficients section-specific. Equal: $p$-value of the test that a coefficient is equal across the four sections. (3) Rate-decision section alone. Driscoll-Kraay standard errors (four lags). $^{*}$, $^{**}$, $^{***}$: 10\%, 5\%, 1\% level.
\end{minipage}
\end{table}

%% file: Tabs/main_lex_15.tex
\begin{table}[htbp]
\centering
\small
\setlength{\tabcolsep}{3pt}
\caption{External stress and episodes: lexical benchmark}\label{tab:main_lex_15}
\begin{tabular}{lccccccc}
\toprule
 & (1) Pooled & \multicolumn{5}{c}{(2) Section-specific coefficients} & (3) Separate \\
\cmidrule(lr){2-2}\cmidrule(lr){3-7}\cmidrule(lr){8-8}
 & Common & Economic & Monetary & Structural & Conclusion & Equal & Rate \\
 &  & analysis & analysis & policies &  & ($p$) & decision \\
\midrule
\multicolumn{8}{l}{\textit{Episodes (reference: Trichet)}} \\
Duisenberg & $1.31^{***}$ & $1.89^{***}$ & $0.86^{***}$ & $0.68^{***}$ & $1.94^{***}$ & 0.00 & $1.37^{***}$ \\
 & $(0.20)$ & $(0.35)$ & $(0.28)$ & $(0.22)$ & $(0.35)$ & & $(0.32)$ \\
Draghi & $-0.32$ & $-0.30$ & $-0.89^{***}$ & $-0.22$ & $0.11$ & 0.02 & $0.63^{*}$ \\
 & $(0.22)$ & $(0.32)$ & $(0.26)$ & $(0.36)$ & $(0.29)$ & & $(0.35)$ \\
Lagarde, old format & $-0.10$ & $0.68$ & $0.05$ & $-0.78$ & $-0.34$ & 0.00 & $0.88^{**}$ \\
 & $(0.27)$ & $(0.45)$ & $(0.30)$ & $(0.53)$ & $(0.37)$ & & $(0.43)$ \\
Lagarde, new format & $0.77^{**}$ & $1.21^{**}$ & $1.39^{***}$ & $0.11$ & $0.30$ & 0.04 & $1.07^{*}$ \\
 & $(0.38)$ & $(0.52)$ & $(0.34)$ & $(0.48)$ & $(0.57)$ & & $(0.57)$ \\
\multicolumn{8}{l}{\textit{External stress (per standard deviation)}} \\
Geopolitical risk & $0.01$ & $0.11$ & $-0.11^{*}$ & $-0.14$ & $0.19^{*}$ & 0.01 & $0.26^{**}$ \\
 & $(0.06)$ & $(0.08)$ & $(0.06)$ & $(0.11)$ & $(0.10)$ & & $(0.10)$ \\
Policy uncertainty & $-0.23^{**}$ & $-0.16$ & $-0.17$ & $-0.33^{**}$ & $-0.26$ & 0.71 & $-0.20$ \\
 & $(0.10)$ & $(0.14)$ & $(0.10)$ & $(0.14)$ & $(0.17)$ & & $(0.16)$ \\
Financial stress (CISS) & $0.16^{**}$ & $-0.04$ & $0.29^{***}$ & $0.19^{*}$ & $0.21^{**}$ & 0.01 & $0.30^{***}$ \\
 & $(0.07)$ & $(0.11)$ & $(0.08)$ & $(0.11)$ & $(0.11)$ & & $(0.10)$ \\
\midrule
Meetings & 231 & 231 & 221 & 208 & 228 & & 231 \\
Within $R^2$ & 0.25 & \multicolumn{5}{c}{0.43} & 0.25 \\
\bottomrule
\end{tabular}
\begin{minipage}{0.98\textwidth}
\footnotesize \textit{Notes}: Novelty (standardized) on dummies for episodes, defined by the terms of the presidents, with Lagarde's term split at the new format of July 2021, and three measures of external stress. (1) Panel of the four sections with section fixed effects and common coefficients. (2) Same panel, all coefficients section-specific. Equal: $p$-value of the test that a coefficient is equal across the four sections. (3) Rate-decision section alone. Driscoll-Kraay standard errors (four lags). $^{*}$, $^{**}$, $^{***}$: 10\%, 5\%, 1\% level.
\end{minipage}
\end{table}

%% file: Tabs/robust_bgem3_15.tex
\begin{table}[htbp]
\centering
\small
\setlength{\tabcolsep}{3pt}
\caption{Robustness of the main model: bge-m3 model}\label{tab:robust_bgem3_15}
\begin{tabular}{lccccccc}
\toprule
 & (1) Pooled & \multicolumn{5}{c}{(2) Section-specific coefficients} & (3) Separate \\
\cmidrule(lr){2-2}\cmidrule(lr){3-7}\cmidrule(lr){8-8}
 & Common & Economic & Monetary & Structural & Conclusion & Equal & Rate \\
 &  & analysis & analysis & policies &  & ($p$) & decision \\
\midrule
\multicolumn{8}{l}{\textit{A. All meetings (231 meetings)}} \\
New minus old format & $0.49$ & $0.39$ & $0.78^{**}$ & $0.26$ & $0.43$ & 0.60 & $0.22$ \\
 & $(0.41)$ & $(0.46)$ & $(0.32)$ & $(0.82)$ & $(0.54)$ & & $(0.34)$ \\
\multicolumn{8}{l}{\textit{B. Without the first three new-format meetings (228 meetings)}} \\
Lagarde, new format & $0.42^{*}$ & $1.26^{***}$ & $1.23^{***}$ & $-0.82^{**}$ & $-0.05$ & 0.00 & $0.08$ \\
 & $(0.23)$ & $(0.39)$ & $(0.36)$ & $(0.37)$ & $(0.38)$ & & $(0.51)$ \\
New format minus Draghi & $0.49^{***}$ & $1.50^{***}$ & $1.50^{***}$ & $-0.61$ & $-0.47$ & 0.00 & $0.15$ \\
 & $(0.17)$ & $(0.23)$ & $(0.26)$ & $(0.39)$ & $(0.29)$ & & $(0.30)$ \\
New minus old format & $0.13$ & $0.16$ & $0.54^{**}$ & $-0.33$ & $0.07$ & 0.41 & $0.05$ \\
 & $(0.23)$ & $(0.41)$ & $(0.27)$ & $(0.56)$ & $(0.44)$ & & $(0.32)$ \\
\multicolumn{8}{l}{\textit{C. Without the first six new-format meetings (225 meetings)}} \\
Lagarde, new format & $0.33$ & $1.28^{***}$ & $1.19^{***}$ & $-0.99^{***}$ & $-0.22$ & 0.00 & $-0.03$ \\
 & $(0.22)$ & $(0.41)$ & $(0.38)$ & $(0.36)$ & $(0.37)$ & & $(0.52)$ \\
New format minus Draghi & $0.43^{***}$ & $1.52^{***}$ & $1.49^{***}$ & $-0.72^{*}$ & $-0.61^{**}$ & 0.00 & $0.07$ \\
 & $(0.16)$ & $(0.25)$ & $(0.27)$ & $(0.39)$ & $(0.29)$ & & $(0.31)$ \\
New minus old format & $0.10$ & $0.19$ & $0.56^{**}$ & $-0.40$ & $-0.06$ & 0.27 & $-0.02$ \\
 & $(0.23)$ & $(0.43)$ & $(0.28)$ & $(0.57)$ & $(0.42)$ & & $(0.33)$ \\
\bottomrule
\end{tabular}
\begin{minipage}{0.98\textwidth}
\footnotesize \textit{Notes}: Model of Table~\ref{tab:main_bgem3_15}, re-estimated on the samples named in the panel headers; only the coefficients discussed in the text are shown. Differences such as `New minus old format' are linear combinations of the period dummies. Measures of external stress per standard deviation of the full sample. Equal: $p$-value of the test that a coefficient is equal across the four sections. Driscoll-Kraay standard errors (four lags). $^{*}$, $^{**}$, $^{***}$: 10\%, 5\%, 1\% level.
\end{minipage}
\end{table}

%% file: Tabs/rotation_17.tex
\begin{table}[htbp]
\centering
\caption{Novelty and the rotation of voting rights: bge-m3 model}\label{tab:rotation}
\begin{tabular}{lcc}
\toprule
 & (1) Pooled & (3) Separate \\
 & Common & Rate decision \\
\midrule
France without vote & $0.12$ & $0.27$ \\
 & $(0.14)$ & $(0.21)$ \\
Italy without vote & $0.11$ & $0.52^{**}$ \\
 & $(0.19)$ & $(0.24)$ \\
Spain without vote & $-0.07$ & $0.47^{*}$ \\
 & $(0.14)$ & $(0.24)$ \\
Netherlands without vote & $0.02$ & $0.38^{**}$ \\
 & $(0.17)$ & $(0.18)$ \\
\midrule
Joint test, $p$-value & 0.827 & 0.134 \\
Minimum detectable effect & 0.41--0.54 & 0.52--0.69 \\
Meetings & 84 & 84 \\
\bottomrule
\end{tabular}
\begin{minipage}{0.95\textwidth}
\footnotesize \textit{Notes}: Models 1 and 3 of Table~\ref{tab:main_bgem3_15} for the meetings from January 2015 to June 2025, with dummies for the central bank without a vote (reference: Germany). Model 2 of Table~\ref{tab:main_bgem3_15} (section-specific coefficients) is not estimated here. Joint test: Wald test of the four dummies. Minimum detectable effect at 80\% power and 5\% level, in standard deviations. Driscoll-Kraay standard errors (four lags). $^{*}$, $^{**}$, $^{***}$: 10\%, 5\%, 1\% level.
\end{minipage}
\end{table}

%% file: Tabs/rotation_app_17.tex
\begin{table}[htbp]
\centering
\small
\caption{Novelty and the rotation of voting rights: mpnet model and lexical benchmark}\label{tab:rotation_app}
\begin{tabular}{lcccc}
\toprule
 & \multicolumn{2}{c}{mpnet} & \multicolumn{2}{c}{Lexical} \\
\cmidrule(lr){2-3}\cmidrule(lr){4-5}
 & (1) Pooled & (3) Separate & (1) Pooled & (3) Separate \\
 & Common & Rate decision & Common & Rate decision \\
\midrule
France without vote & $0.18$ & $-0.20$ & $0.09$ & $0.27$ \\
 & $(0.16)$ & $(0.27)$ & $(0.12)$ & $(0.28)$ \\
Italy without vote & $0.07$ & $0.29$ & $0.04$ & $0.08$ \\
 & $(0.14)$ & $(0.24)$ & $(0.12)$ & $(0.28)$ \\
Spain without vote & $0.01$ & $0.09$ & $0.02$ & $0.07$ \\
 & $(0.15)$ & $(0.24)$ & $(0.13)$ & $(0.27)$ \\
Netherlands without vote & $0.08$ & $0.13$ & $0.02$ & $0.13$ \\
 & $(0.18)$ & $(0.26)$ & $(0.13)$ & $(0.26)$ \\
\midrule
Joint test, $p$-value & 0.680 & 0.142 & 0.955 & 0.897 \\
Minimum detectable effect & 0.40--0.52 & 0.67--0.78 & 0.33--0.37 & 0.75--0.81 \\
Meetings & 84 & 84 & 84 & 84 \\
\bottomrule
\end{tabular}
\begin{minipage}{0.95\textwidth}
\footnotesize \textit{Notes}: Models 1 and 3 of Table~\ref{tab:main_bgem3_15} for the meetings from January 2015 to June 2025, with dummies for the central bank without a vote (reference: Germany). Model 2 of Table~\ref{tab:main_bgem3_15} (section-specific coefficients) is not estimated here. Joint test: Wald test of the four dummies. Minimum detectable effect at 80\% power and 5\% level, in standard deviations. Driscoll-Kraay standard errors (four lags). $^{*}$, $^{**}$, $^{***}$: 10\%, 5\%, 1\% level.
\end{minipage}
\end{table}

%% file: Tabs/rotation_k_17.tex
\begin{table}[htbp]
\centering
\small
\caption{Novelty and the rotation of voting rights without the first new-format meetings: bge-m3 model}\label{tab:rotation_k_17}
\begin{tabular}{lcccc}
\toprule
 & \multicolumn{2}{c}{Without first three} & \multicolumn{2}{c}{Without first six} \\
\cmidrule(lr){2-3}\cmidrule(lr){4-5}
 & (1) Pooled & (3) Separate & (1) Pooled & (3) Separate \\
 & Common & Rate decision & Common & Rate decision \\
\midrule
France without vote & $0.12$ & $0.30$ & $0.02$ & $0.22$ \\
 & $(0.14)$ & $(0.21)$ & $(0.12)$ & $(0.20)$ \\
Italy without vote & $0.11$ & $0.52^{**}$ & $0.13$ & $0.54^{**}$ \\
 & $(0.18)$ & $(0.23)$ & $(0.18)$ & $(0.23)$ \\
Spain without vote & $-0.10$ & $0.46^{*}$ & $-0.13$ & $0.42^{*}$ \\
 & $(0.15)$ & $(0.25)$ & $(0.15)$ & $(0.24)$ \\
Netherlands without vote & $-0.13$ & $0.32^{*}$ & $-0.16$ & $0.29^{*}$ \\
 & $(0.14)$ & $(0.18)$ & $(0.15)$ & $(0.17)$ \\
\midrule
Joint test, $p$-value & 0.395 & 0.167 & 0.316 & 0.145 \\
Minimum detectable effect & 0.39--0.50 & 0.50--0.71 & 0.35--0.52 & 0.49--0.69 \\
Meetings & 81 & 81 & 78 & 78 \\
\bottomrule
\end{tabular}
\begin{minipage}{0.95\textwidth}
\footnotesize \textit{Notes}: Models 1 and 3 of Table~\ref{tab:main_bgem3_15} for the meetings from January 2015 to June 2025, with dummies for the central bank without a vote (reference: Germany). Model 2 of Table~\ref{tab:main_bgem3_15} (section-specific coefficients) is not estimated here. Joint test: Wald test of the four dummies. Minimum detectable effect at 80\% power and 5\% level, in standard deviations. Driscoll-Kraay standard errors (four lags). $^{*}$, $^{**}$, $^{***}$: 10\%, 5\%, 1\% level.
\footnotesize The first three or six meetings in the new format (from July 2021) are dropped.
\end{minipage}
\end{table}

%% file: Tabs/members_20.tex
\begin{table}[htbp]
\centering
\footnotesize
\caption{Members of the Governing Council, part 1}\label{tab:members_20}
\begin{tabular}{llccc}
\toprule
Member & Seat & Term & Speeches & Person effect \\
\midrule
Christian Noyer & EB & 1998-06--2002-05 & 119 & $-0.05$ \\
Otmar Issing & EB & 1998-06--2006-06 & 18 & $0.25$ \\
Tommaso Padoa-Schioppa & EB & 1998-06--2005-06 &  &  \\
Willem F Duisenberg & EB & 1998-06--2003-10 & 130 & $-0.07$ \\
Lucas Papademos & EB & 2002-06--2010-06 & 70 & $0.02$ \\
Gertrude Tumpel-Gugerell & EB & 2003-06--2011-06 & 25 & $0.00$ \\
Jean-Claude Trichet & EB & 2003-11--2011-11 & 420 & $0.14$ \\
José Manuel González-Páramo & EB & 2004-06--2012-06 & 39 & $-0.01$ \\
Lorenzo Bini Smaghi & EB & 2005-05--2012-02 & 63 & $0.21$ \\
Jürgen Stark & EB & 2006-05--2012-02 & 48 & $0.33$ \\
Vítor Constâncio & EB & 2010-04--2018-07 & 97 & $-0.19$ \\
Peter Praet & EB & 2011-04--2019-07 & 130 & $-0.34$ \\
Mario Draghi & EB & 2011-10--2019-11 & 288 & $-0.29$ \\
Benoît Cœuré & EB & 2011-11--2020-01 & 190 & $-0.13$ \\
Jörg Asmussen & EB & 2011-11--2014-01 & 21 & $0.22$ \\
Yves Mersch & EB & 2012-11--2021-01 & 126 & $0.16$ \\
Sabine Lautenschläger & EB & 2013-12--2019-11 & 34 & $0.29$ \\
Luis de Guindos & EB & 2018-04--2026-06 & 79 & $-0.06$ \\
Philip R. Lane & EB & 2019-04-- & 91 & $-0.05$ \\
Christine Lagarde & EB & 2019-10-- & 154 & $0.03$ \\
Fabio Panetta & EB & 2020-01--2023-11 & 63 & $-0.25$ \\
Isabel Schnabel & EB & 2020-01-- & 58 & $0.11$ \\
Frank Elderson & EB & 2020-11-- & 22 & $-0.04$ \\
Piero Cipollone & EB & 2023-10-- & 15 & $-0.04$ \\
Klaus Liebscher & AT & 1999-01--2008-06 & 35 & $0.02$ \\
Ewald Nowotny & AT & 2008-05--2019-10 & 23 & $0.08$ \\
Robert Holzmann & AT & 2019-08--2025-10 & 11 & $0.26$ \\
Guy Quaden & BE & 1999-03--2011-05 & 21 & $-0.16$ \\
Luc Coene & BE & 2011-04--2015-03 &  &  \\
Jan Smets & BE & 2015-02--2019-01 & 5 & $0.07$ \\
Pierre Wunsch & BE & 2018-12-- &  &  \\
Athanasios Orphanides & CY & 2008-01--2012-06 &  &  \\
Panicos Demetriades & CY & 2012-05--2014-06 &  &  \\
Chrystalla Georghadji & CY & 2014-04--2019-04 &  &  \\
Constantinos Herodotou & CY & 2019-03--2024-05 &  &  \\
Christodoulos Patsalides & CY & 2024-04-- &  &  \\
Ernst Welteke & DE & 1999-09--2004-04 & 19 & $0.01$ \\
Axel Weber & DE & 2004-04--2011-05 & 55 & $0.28$ \\
Jens Weidmann & DE & 2011-04--2022-01 & 143 & $0.91$ \\
Joachim Nagel & DE & 2021-12-- & 86 & $0.10$ \\
Andres Lipstok & EE & 2011-01--2012-07 &  &  \\
Ardo Hansson & EE & 2012-06--2019-07 &  &  \\
Madis Müller & EE & 2019-06--2026-07 &  &  \\
Jaime Caruana & ES & 2000-07--2006-08 & 16 & $0.02$ \\
Miguel Fernández Ordóñez & ES & 2006-07--2012-07 & 35 & $-0.08$ \\
Luis María Linde & ES & 2012-06--2018-07 & 52 & $-0.22$ \\
\bottomrule
\end{tabular}
\begin{minipage}{0.95\textwidth}
\footnotesize \textit{Notes}: Members with a term between January 2002 and June 2025. Seat: Executive Board (EB) or national central bank (country code). Term: reconstructed from archived versions of the ECB's website (first and last month seen, from July 2004); starts before July 2004 from \citet{Heinemann2026}; open end: in office at the end of the sample. Speeches and person effect refer to the person, not the seat. Speeches: speeches with a hawk-dove score during the Council term. Person effect: person fixed effect from a regression of the hawk-dove scores of \citet{Heinemann2026} on person and quarter fixed effects, centred, for members with at least five scored speeches (Section~\ref{sec:bargain}).
\end{minipage}
\end{table}

\begin{table}[htbp]
\centering
\footnotesize
\caption{Members of the Governing Council, part 2}
\begin{tabular}{llccc}
\toprule
Member & Seat & Term & Speeches & Person effect \\
\midrule
Pablo Hernández de Cos & ES & 2018-06--2024-07 & 87 & $-0.02$ \\
José Luis Escrivá & ES & 2024-09-- &  &  \\
Matti Vanhala & FI & 1999-01--2004-07 &  &  \\
Erkki Liikanen & FI & 2004-07--2018-08 & 50 & $-0.06$ \\
Olli Rehn & FI & 2018-07-- & 72 & $-0.17$ \\
Jean-Claude Trichet & FR & 1999-01--2003-10 & 420 & $0.14$ \\
Christian Noyer & FR & 2003-10--2015-11 & 119 & $-0.05$ \\
François Villeroy de Galhau & FR & 2015-10--2026-06 & 156 & $0.00$ \\
Lucas Papademos & GR & 2001-01--2002-05 & 70 & $0.02$ \\
Nicholas C Garganas & GR & 2002-06--2008-06 & 10 & $0.19$ \\
Georgios Provopoulos & GR & 2008-05--2014-06 & 13 & $-0.31$ \\
Yannis Stournaras & GR & 2014-05-- & 70 & $-0.16$ \\
Boris Vujčić & HR & 2023-01--2026-06 & 5 & $-0.29$ \\
Maurice O’Connell & IE & 1999-01--2002-02 &  &  \\
John Hurley & IE & 2002-03--2009-10 & 35 & $-0.09$ \\
Patrick Honohan & IE & 2009-09--2015-12 & 25 & $-0.03$ \\
Philip R. Lane & IE & 2015-11--2019-07 & 91 & $-0.05$ \\
Sharon Donnery & IE & 2019-05--2019-10 &  &  \\
Gabriel Makhlouf & IE & 2019-09-- & 61 & $-0.02$ \\
Antonio Fazio & IT & 1999-01--2006-02 & 13 & $-0.17$ \\
Mario Draghi & IT & 2006-01--2011-11 & 288 & $-0.29$ \\
Ignazio Visco & IT & 2011-10--2023-11 & 97 & $-0.21$ \\
Fabio Panetta & IT & 2023-10-- & 63 & $-0.25$ \\
Vitas Vasiliauskas & LT & 2015-01--2021-05 &  &  \\
Gediminas Šimkus & LT & 2021-04-- &  &  \\
Yves Mersch & LU & 1999-01--2013-01 & 126 & $0.16$ \\
Gaston Reinesch & LU & 2012-12-- &  &  \\
Ilmārs Rimšēvičs & LV & 2014-01--2020-01 &  &  \\
Mārtiņš Kazāks & LV & 2019-12-- &  &  \\
Michael Bonello & MT & 2008-01--2011-07 & 11 & $0.04$ \\
Josef Bonnici & MT & 2011-06--2016-09 & 6 & $-0.30$ \\
Mario Vella & MT & 2016-07--2021-02 & 6 & $0.17$ \\
Edward Scicluna & MT & 2021-01--2026-02 & 6 & $-0.04$ \\
Nout Wellink & NL & 1999-01--2011-07 & 31 & $-0.10$ \\
Klaas Knot & NL & 2011-06--2025-08 & 63 & $0.15$ \\
Vítor Constâncio & PT & 2000-02--2010-06 & 97 & $-0.19$ \\
Carlos Costa & PT & 2010-05--2020-08 & 14 & $0.23$ \\
Mário Centeno & PT & 2020-07--2025-11 & 14 & $-0.27$ \\
Mitja Gaspari & SI & 2007-01--2007-06 &  &  \\
Marko Kranjec & SI & 2007-05--2013-08 &  &  \\
Boštjan Jazbec & SI & 2013-07--2018-07 &  &  \\
Boštjan Vasle & SI & 2018-12--2025-02 & 5 & $0.00$ \\
Ivan Šramko & SK & 2009-01--2010-03 &  &  \\
Jozef Makúch & SK & 2010-01--2019-07 &  &  \\
Peter Kažimír & SK & 2019-05-- &  &  \\
\bottomrule
\end{tabular}
\begin{minipage}{0.95\textwidth}
\footnotesize \textit{Notes}: Members with a term between January 2002 and June 2025. Seat: Executive Board (EB) or national central bank (country code). Term: reconstructed from archived versions of the ECB's website (first and last month seen, from July 2004); starts before July 2004 from \citet{Heinemann2026}; open end: in office at the end of the sample. Speeches and person effect refer to the person, not the seat. Speeches: speeches with a hawk-dove score during the Council term. Person effect: person fixed effect from a regression of the hawk-dove scores of \citet{Heinemann2026} on person and quarter fixed effects, centred, for members with at least five scored speeches (Section~\ref{sec:bargain}).
\end{minipage}
\end{table}